\documentclass[article, twocolumn,
   aps, pra,
  amsmath,amssymb,
  longbibliography,
  ]{revtex4-2}
\usepackage{graphicx,color}
\usepackage{comment}
\usepackage{amsmath}
\usepackage{natbib}
\usepackage{epsfig}
\usepackage{comment}
\begin{document}

\title{Viscoelastic description of Langmuir mode and its negative dispersion in one-component plasmas}

\author{S. A. Khrapak}\email{Email: Sergey.Khrapak@gmx.de} 

\affiliation{Joint Institute for High Temperatures, Russian Academy of Sciences, 125412 Moscow, Russia}

\begin{abstract}
A viscoelastic approach that describes the long-wavelength dispersion of the Langmuir mode in
the classical one-component plasma (OCP) is presented. The main objective of this simple approach is to correctly capture the onset of negative dispersion at the crossover between ideal plasma (gas-like) and strongly coupled plasma (liquid-like) dynamics. In this regime, known as Frenkel crossover, the bulk and shear relaxation times are comparable with the oscillation period, and neither purely viscous nor elastic responses are appropriate. The proposed viscoelastic approach predicts the onset of negative dispersion with remarkable precision. Its accuracy in weak- and strong coupling regimes, advantage over previous approaches, and potential relevance to other fluids are briefly discussed.   
\end{abstract}

\date{\today}

\maketitle

\section{Introduction}

The one-component-plasma (OCP) is an idealized physical system of identical electrically charged point-like particles immersed in a uniform neutralizing background of opposite
charge. This neutralizing background ensures charge neutrality and thermodynamic stability of the system. The OCP plays a central role in the context of strongly coupled plasma physics~\cite{BrushJCP1966,BausPR1980,IchimaruRMP1982,FortovBook-StronglyCoupledPlasma,DubinRMP1999}.

In addition, it represents a useful toy model in the field of condensed matter. At strong coupling, the OCP does not behave like a disordered plasma anymore, it starts to resemble a fluid or even a solid. In the OCP particles are interacting with each other via an extremely soft and long-ranged repulsive Coulomb potential. This is the opposite limiting case of extremely steep interaction in a system of rigid spheres, another popular model in condensed matter. The special properties of the interaction potential are encoded in the thermodynamic and dynamical behavior of the system. The properties of the
OCP are determined by the single coupling parameter $\Gamma = e^2/aT$, where $e$ is the particle charge, $a=(4\pi n/3)^{-1/3}$ is the Wigner-Seitz radius, $n$ is the particle density, and $T$ is the temperature expressed in energy units ($\equiv k_{\rm B}T$).

In certain aspects, the properties of the OCP are very similar to those of other model and real condensed matter systems. For example, the transport coefficients of self-diffusion, shear viscosity, and thermal conductivity, expressed in macroscopic units, are close to those of Lennard-Jones and liquefied noble gas fluids and exhibit excess entropy scaling~\cite{RosenfeldPRA1977,DaligaultPRL2006,KhrapakPoF2022,KhrapakPRE09_2024}. The Stokes-Einstein relation between self-diffusion and shear viscosity coefficients is obeyed with high accuracy at strong coupling~\cite{DaligaultPRL2006,KhrapakMolPhys2019,KhrapakPRE10_2021,KhrapakMolecules12_2021}. A vibrational model of heat transport applies equally well to the OCP as well as to other simple model fluids~\cite{KhrapakPRE01_2021,KhrapakPoP08_2021,KhrapakPRE12_2023}. Because the interaction potential is purely repulsive, OCP does not exhibit liquid-vapor coexistence and a critical point. In this sense, the system is always in the supercritical regime. However, a fluid-solid phase transition takes place upon compressing or cooling the system. This phase transition is known as Wigner crystallization and occurs at $\Gamma\simeq 175$~\cite{DubinRMP1999,DaligaultPRL2006,KhrapakCPP2016}. At even higher coupling, a glass transition in the supercooled OCP has been predicted~\cite{IchimaruPRL1986,CardenasPhysB2004,YazdiPRE2014,CastelloMolecules2021,KhrapakJCP2024_glass}. At intermediate coupling, the transition from gas-like to fluid-like dynamics takes place~\cite{DaligaultPRL2006,DonkoPRL2002}. This transition is commonly termed the Frenkel dynamical crossover~\cite{BrazhkinPRE2012,BrazhkinPRL2013,TrachenkoBook,KhrapakPRE07_2025} and has recently been located at ar $\Gamma\simeq 10$~\cite{HuangPRR2023,YuPRE2024}. This regime will be of particular attention in the discussion that follows. 

Among unconventional properties of the OCP fluid, associated with the soft- and long range interaction potential, is the dispersion of the longitudinal collective mode. Unlike in conventional substances, the longitudinal mode exhibits a plasmon dispersion instead of the conventional acoustic one.  In the weakly coupled ideal gas limit, the familiar Bohm-Gross dispersion relation applies~\cite{BohmPR1949}  
\begin{equation}\label{Bohm-Gross}
\omega^2 = \omega_{\rm p}^2+3k^2v_{\rm T}^2,      
\end{equation}
where $\omega$ is the wave frequency, $k$ is the wave vector, $\omega_{\rm p}=\sqrt{4\pi e^2n/m}$ is the plasma frequency, $v_{\rm T}=\sqrt{T/m}$ is the thermal velocity and $m$ is the mass of particles. The Bohm-Gross kinetic term results in the positive dispersion of the Langmuir wave ($d\omega/dk>0$). However, the dispersion is not always positive. As the coupling increases and the interparticle correlations set in, a crossover to the fluid-like regime takes place. One particular manifestation of this crossover is the onset of negative dispersion, expressed mathematically as $d\omega/dk<0$ at $k\rightarrow 0$, contrasting the prediction of the mean-field theory of Eq.~(\ref{Bohm-Gross}).
 
The onset of negative dispersion was first discovered in early molecular dynamics (MD) simulations of OCP~\cite{HansenPRL1974}.
Recent MD simulations, designed specifically to investigate the onset of negative dispersion, located the transition in a narrow range of $\Gamma$ between $9.5$ and $10$~\cite{MithenAIP2012,KorolovCPP2015}. Models of varying complexity and persuasiveness have been proposed focusing specifically on the onset~\cite{CariniPLA1980,HansenJPL1981,KhrapakPoP10_2016}, or discussed within the framework of more general approaches~\cite{KahlertPoP2024,KrimansPoF2024}.

The purpose of this paper is to demonstrate that the onset of negative dispersion can be easily and accurately described using the conventional set of fluid equations combined with Maxwell's framework of viscoelasticity, encoded in a specific frequency dependence of the transport coefficients. This simple approach is physically transparent and contains no free parameters. An analysis of recent numerical data on the bulk and shear viscosity coefficients and the corresponding relaxation times suggests that neither the viscous nor the elastic description is sufficient. Indeed, the relaxation times are comparable to the inverse plasma frequency in the regime where the onset of negative dispersion occurs. This represents an important example of a situation where the competition between viscous and elastic behaviors determines the collective properties of a fluid. A detailed comparison with existing simulation results and theoretical approaches is presented. The level of agreement with existing benchmark results is very high, suggesting that the approach may have broader applicability, for example, to Yukawa fluids and related systems. Generalization of the approach should be relatively straightforward. 

\section{Viscoelastic model}

The longitudinal Langmuir mode is described by the following set containing continuity, momentum (Navier-Stokes)~\cite{LL_Fluids}, and Poisson equations:
\begin{align}
 \frac{\partial n}{\partial t}+\nabla (n{\bf v}) = 0, \\
 mn\left[\frac{\partial {\bf v}}{\partial t}+({\bf v\nabla}){\bf v}\right]=ne\delta{\bf E}-\nabla P+\eta\Delta{\bf v}+\nonumber \\+\left(\xi+\frac{\eta}{3}\right)\nabla(\nabla {\bf v}),\\
 \nabla \delta {\bf E}=4\pi e\delta n.
\end{align}
Here, ${\bf v}$ is the velocity, $P$ is the pressure, $\eta$ is the shear viscosity, $\xi$ is the bulk viscosity, and $\delta {\bf E}$ is the electric field perturbation. This set of equations is then linearized using a standard procedure. It is assumed that $n=n_0+\delta n$, ${\bf v}=\delta {\bf v}$, and $P=P_0+\delta P$, with $\delta P=(\partial P/\partial n)_S\delta n=(K_0/n_0)\delta n$, where $K_0$ is the adiabatic bulk modulus. The use of the adiabatic bulk modulus, as in the hydrodynamic description of ordinary sound waves~\cite{LL_Fluids}, may seem less obvious for the plasmon mode. However, as demonstrated by Vieillefosse and Hansen~\cite{VieillefossePRA1975} and, more recently, by K\"ahlert~\cite{KahlertPoP2024}, the adiabatic pressure response also emerges in the long-wavelength limit of the plasmon mode when temperature perturbations are properly accounted for. Thus, the adiabatic bulk modulus enters the plasmon dispersion through order $k^2$, even though temperature perturbations are not explicitly retained in the reduced equations. This is sufficient for the present purpose, since the onset of negative dispersion is determined by the coefficient of the $k^2$ term in the long-wavelength plasmon dispersion. Assuming all perturbations to be proportional to $\exp(i{\bf kr}-i\omega t)$, linearization yields
\begin{equation}\label{linearized}
\omega^2=\omega_{\rm p}^2+\frac{k^2}{mn}K_0-i\frac{k^2\omega}{mn}\left(\xi+\frac43\eta\right).
\end{equation}

To comply with viscoelasticity, it is next assumed that the viscosity coefficients exhibit a frequency dependence of the form 
\begin{equation}\label{Maxwell}
\xi (\omega) = \frac{\xi}{1-i\omega \tau_b}, \quad \eta (\omega) = \frac{\eta}{1-i\omega \tau_s}.
\end{equation}
Maxwell's treatment of viscoelasticity is equivalent to using this particular frequency-dependence~\cite{ZwanzigJCP1965}. The quantities $\tau_b$ and $\tau_s$ represent the bulk and shear relaxation times, respectively. Generally, for $\omega\tau\ll 1$ a fluid exhibits viscous flow, while for $\omega\tau\gg 1$ the fluid responds elastically similarly to a solid. The standard definitions of bulk and shear relaxation times are~\cite{MountainJCP1966,MountainJCP1968,Meier2002} 
\begin{equation}\label{relaxation}
\tau_b=\frac{\xi}{K_{\infty}-K_0}, \quad \tau_s = \frac{\eta}{G_{\infty}},   
\end{equation}
where $K_{\infty}$ and $G_{\infty}$ are the infinite frequency (instantaneous) elastic bulk and shear moduli. General expressions relating instantaneous elastic moduli to the pairwise interaction potential and the radial distribution function (RDF) were derived by Zwanzig and Mountain~\cite{ZwanzigJCP1965}. For the OCP, the presence of neutralizing background has to be taken into account and this is usually done within the quasi-localized charge approximation (QLCA)~\cite{GoldenPoP2000}. 
In the special case of OCP, elastic moduli can be easily related to the excess (over ideal gas kinetic contribution) energy of the system. For completeness, we present the corresponding expressions below~\cite{ZwanzigJCP1965,GoldenPoP2000,KhrapakPoP10_2016}:
\begin{multline}\label{bulk_modulus}
\frac{K_{\infty}}{nT}=\frac53-\frac{2\pi n}{9T}\int drr^3\left[g(r)-1\right]\left[2\phi'(r)-r\phi''(r)\right] \\ =\frac53+\frac49u_{\rm ex}(\Gamma),
\end{multline}
\begin{multline}\label{shear_modulus}
\frac{G_{\infty}}{nT}=1+\frac{2\pi n}{15T}\int dr\left[g(r)-1\right]\frac{d}{dr}\left[r^4\frac{d\phi}{dr}\right] \\ =1-\frac{2}{15}u_{\rm ex}(\Gamma).
\end{multline}
In the case considered, $\phi(r)=e^2/r$ is the repulsive Coulomb potential and the excess energy is  
\begin{multline}
u_{\rm ex}=\frac{2\pi n}{T}\int_0^{\infty}drr^2\phi(r)\left[g(r)-1\right]  \\= \frac{2\pi ne^2}{T}\int_0^{\infty}r\left[g(r)-1\right]dr.   
\end{multline}
The instantaneous longitudinal elastic modulus is 
\begin{equation}\label{M}
\frac{M_{\infty}}{nT}=\frac{K_{\infty}}{nT}+\frac43\frac{G_{\infty}}{nT}=3+\frac4{15}u_{\rm ex}.   
\end{equation}

In the context of the Langmuir excitations, we have to compare the relaxation times with the characteristic excitation frequency $\omega_{\rm p}$. Using the definitions (\ref{relaxation}) along with Eqs.~(\ref{bulk_modulus}) and (\ref{shear_modulus}) the values of $\omega_{\rm p}\tau_s$ and $\omega_{\rm p}\tau_b$ are calculated. For this calculation a simple approximation for excess energy is used~\cite{KhrapakCPP2016} 
\begin{equation}\label{uex}
u_{\rm ex}(\Gamma)= -0.9\Gamma + 0.5944\Gamma^{1/3}- 0.2786,    
\end{equation}
based on extensive Monte Carlo simulations by Caillol~\cite{CaillolJCP1999}. This fit is clearly not accurate in the vicinity of $\Gamma=0$, since the correct result $u_{\rm ex}=0$ is not reproduced. However, at strong coupling, $\Gamma>1$, the accuracy of Eq.~(\ref{uex}) should be sufficient. The adiabatic bulk modulus is estimated from the same equation of state using the equations provided in Ref.~\cite{KhrapakPRE03_2015}. Finally, the values of shear viscosity $\eta$ are taken from Ref.~\cite{DaligaultPRE2014} and the values of bulk viscosity $\xi$ are taken from Ref.~\cite{LeVanPRE2025}.

\begin{figure}
\includegraphics[width=8cm]{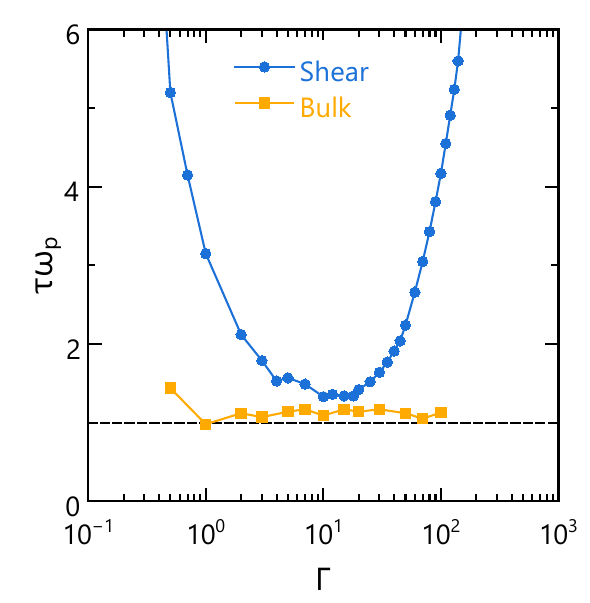}
\caption{(Color online) Reduced shear relaxation time $\tau_s\omega_{\rm p}$ (circles)  and bulk relaxation time $\tau_b\omega_{\rm p}$ (squares) of the OCP versus the coupling parameter $\Gamma$. The horizontal dashed line corresponds to the boundary between the viscous ($\tau\omega_{\rm p}<1$) and elastic  ($\tau\omega_{\rm p}>1$) behaviors.}
\label{Fig1}
\end{figure}

The shear and bulk relaxation times, expressed in units of inverse plasma frequency $\omega_{\rm p}^{-1}$, are shown in Fig.~\ref{Fig1} as functions of the coupling parameter $\Gamma$. It is observed that in the Frenkel crossover regime both relaxation times are comparable to the inverse oscillation frequency. The reduced shear relaxation time increases in the weak coupling ($\Gamma\ll 1$) and strong coupling ($\Gamma\gg 1$) regimes. The reduced bulk relaxation time is confined to a relatively narrow window $\tau_s\omega_{\rm p}\simeq 1.1\pm 0.1$ across coupling strengths $1\leq\Gamma\leq 100$. Figure~\ref{Fig1} implies that neither purely viscous nor purely elastic regimes can be invoked to describe the onset of negative dispersion in the OCP. Figure~\ref{Fig1} provides strong support for the claim that the conventional hydrodynamic description is not valid for the OCP at any coupling strength~\cite{MithenPRE2011}. 

The present viscoelastic model exhibits two limiting regimes. In the hypothetical viscous limit
($\omega\tau_s\ll 1$, $\omega\tau_b\ll 1$),
neglecting damping, we obtain
\begin{equation}\label{visc}
\omega^2=\omega_{\rm p}^2+\frac{k^2}{mn}K_0.
\end{equation}
In the opposite high-frequency elastic limit ($\omega\tau_s\gg 1$, $\omega\tau_b\gg 1$),
we obtain
\begin{equation}\label{elast}
\omega^2=\omega_{\rm p}^2+
\frac{k^2}{mn}\left(K_{\infty}+\frac{4}{3}G_{\infty}\right)
=\omega_{\rm p}^2+\frac{k^2}{mn}M_{\infty}.
\end{equation}
The latter reproduces the correct high-frequency elastic response.

\begin{figure}
\includegraphics[width=8cm]{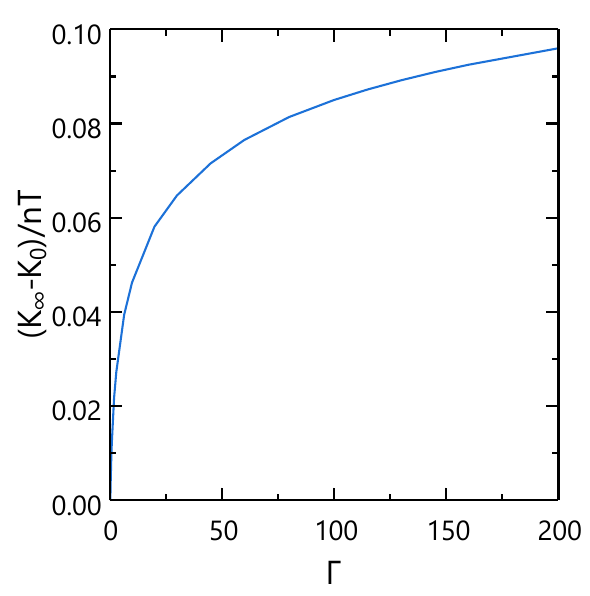}
\caption{(Color online) The difference $K_{\infty}-K_0$ as a function of the coupling parameter $\Gamma$. }
\label{Fig2}
\end{figure}

However, as clearly shown in Fig.~\ref{Fig1}, neither of these limits is actually realized in the crossover region. To analyse this regime, yet another simplification is appropriate. We can neglect the bulk viscosity of the OCP compared to the shear viscosity in Eq.~(\ref{linearized}). This is justified by a recent finding by LeVan and Baalrud, who demonstrated that the bulk viscosity is at least an order of magnitude smaller than the shear viscosity across all coupling strengths in the OCP~\cite{LeVanPRE2025}. They also analyzed generalized frequency-dependent coefficients and concluded that shear viscosity always dominates, except at frequencies exceeding approximately $2\omega_{\rm p}$, where they become comparable (but the bulk viscosity remains smaller)~\cite{LeVanPRE2025}. This is consistent with our previous knowledge and usual assumptions~\cite{VieillefossePRA1975,KahlertPoP2024}. The neglect of the bulk viscosity results is some inconsistency of the high-frequency dispersion relation, because we now get   
\begin{equation}\label{inconist}
\omega^2=\omega_{\rm p}^2+\frac{k^2}{mn}\left(K_{0}+\frac43 G_{\infty}\right),
\end{equation}
instead of the correct expression (\ref{elast}). However, this inconsistency is of no practical consequence in our approach because the difference between $K_{\infty}$ and $K_0$ is vanishingly small in the OCP at all coupling strengths. This is illustrated in Fig.~\ref{Fig2}, where the difference  $K_{\infty}-K_0$ is plotted as a function of $\Gamma$. Note that at $\Gamma=0$ we have  $K_{\infty}=K_0=\tfrac53 nT$, while at $\Gamma=200$ we have  $K_{\infty}\simeq K_0\simeq -77nT$. This provides further evidence that the bulk viscosity can be neglected altogether. 

In situations where $K_{\infty}$ and $K_0$ differ appreciably, but the bulk viscosity is negligible, the modified relaxation time 
\begin{equation}
\tau_l = \frac{\eta}{G_{\infty}+\tfrac34(K_{\infty}-K_0)}
\end{equation}
can be used to ensure consistency with the high-frequency elastic limit. This expression is equivalent to the longitudinal relaxation time~\cite{KahlertPRR2020} when the bulk viscosity is negligible. In the present case, however, such a modification is unnecessary.

\section{Results}

With all the approximations made, the dispersion relation of the Langmuire mode in the viscoelastic regime becomes
\begin{equation}\label{viscoelast}
\omega^2=\omega_{\rm p}^2+\frac{k^2}{mn}K_{0}+\frac43\frac{k^2\omega_{\rm p}\eta}{mn}\frac{\omega_{\rm p}\tau_s}{1+\omega_{\rm p}^2\tau_s^2},
\end{equation}
where in the last term, it is taken into account that $\omega\simeq\omega_{\rm p}$ in the long wavelength limit. It makes sense to rewrite it in the simplified form as
\begin{equation}\label{eff_disp}
\omega^2 = \omega_{\rm p}^2+k^2c^2.   
\end{equation}
The parameter $c$ has dimensions of the velocity, but is not related to any physical velocity. The change in signs from $c^2>0$ to  $c^2<0$ would indicate the onset of the negative dispersion, which is investigated here.  

\begin{figure}
\includegraphics[width=8cm]{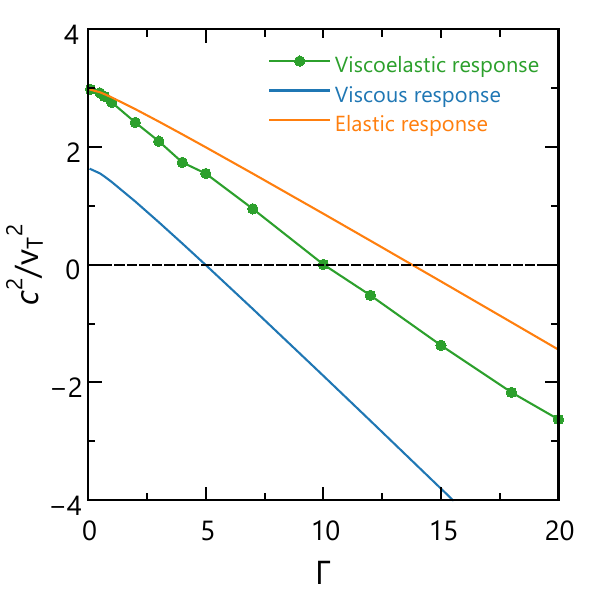}
\caption{(Color online) The parameter $c^2$ in Eq.~(\ref{eff_disp}). Three different curves correspond to viscoelastic, elastic, and viscous responses, respectively. The horizontal dashed line makes it easier to identify the onset of negative dispersion.}
\label{Fig3}
\end{figure}

The parameter $c^2$ has been calculated in the viscous (\ref{visc}),  elastic (\ref{elast}), and viscoelastic  (\ref{viscoelast}) regimes. The results are shown in Fig.~\ref{Fig3}. The onset of negative dispersion occurs at $\Gamma\simeq 5$ in the viscous, at $\Gamma\simeq 14$ in the elastic, and at $\Gamma\simeq 10$ in the viscoelastic regimes. The latter result is in agreement with the simulations in Ref.~\cite{MithenAIP2012,KorolovCPP2015}. Fig.~\ref{Fig3} clearly demonstrate that neither the viscous nor the elastic regimes are reliable in the vicinity of the onset of negative dispersion. At this point, it is useful to compare our results in more detail with existing numerical results and with other approaches that do not directly rely on viscoelastic effects.

\begin{figure}
\includegraphics[width=8cm]{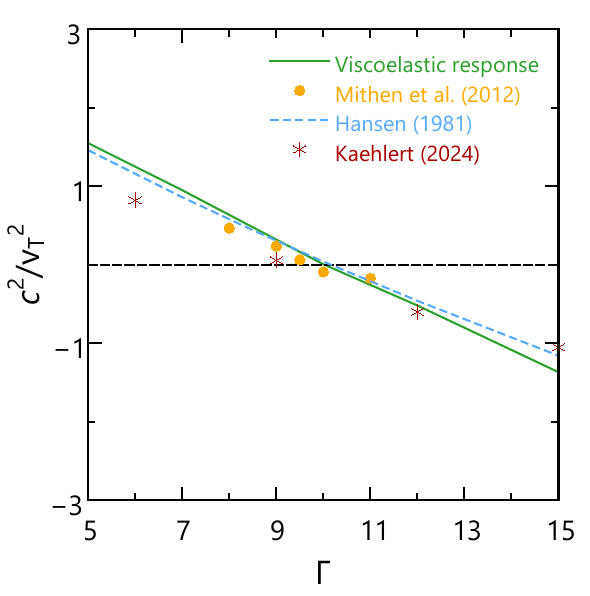}
\caption{(Color online) The parameter $c^2$ in Eq.~(\ref{eff_disp}) in the vicinity of the onset of negative dispersion. The solid line corresponds to the present viscoelastic model. The dashed line is a memory-function approach by Hansen~\cite{HansenJPL1981}. Orange dots correspond to fitting formula of Mithen {\it et al}.~\cite{MithenAIP2012} and the values marked with an asterisk are those reported by K\"ahlert~\cite{KahlertPoP2024}}.  
\label{Fig4}
\end{figure}

In a recent work K\"ahlert studied the dynamic local field correction (LFC) of the classical OCP with molecular dynamics simulations and analytical theory~\cite{KahlertPoP2024}. The results provided access to the plasmon dispersion and were used to test the accuracy of various theoretical approaches. The derived dispersion relation reads
\begin{equation}\label{Kahlert}
 \omega^2\simeq \omega_{\rm p}^2+\left[\frac1{\Gamma}-\alpha_r(\omega_{\rm p})\right]k^2a^2\omega_{\rm p}^2,   
\end{equation}
where $\alpha_r(\omega_{\rm p})$ is the coefficient for the long wavelength limit of the LFC at $\omega=\omega_{\rm p}$. The $1/\Gamma$ term in the square brackets is the conventional Bohm-Gross term; the coefficient $\alpha_r(\omega_{\rm p})$ is responsible for correlations within the LFC. The coefficient $\alpha_r(\omega_{\rm p})$ was computed numerically and plotted in Fig. 9 of Ref.~\cite{KahlertPoP2024}. An excellent comparison with existing approaches indicated that hydrodynamic approach (based on the equations of Vieillefosse and Hansen~\cite{VieillefossePRA1975}) does not provide accurate prediction for the plasmon dispersion. A modification of the viscoelastic model of Ichimaru and Tanaka~\cite{IchimaruPRL1986,TanakaPRA1987} provides reasonable results at strong coupling, but exhibits large deviations from the MD data at moderate $\Gamma$ of interest here. The ``extended QLCA'' appears as a good approximation for $\alpha_r(\omega_{\rm p})$ at $\Gamma>40$, but not in the regime where the transition from positive to negative dispersion occurs. A previous approach by the present author~\cite{KhrapakPoP10_2016} yields a good estimate of the onset of negative dispersion, but does not describe well the dependence of $\alpha_r(\omega_{\rm p})$ on $\Gamma$ in general (we will discuss this in more detail below). On the other hand, the numerical results by Mithen {\it et al.}~\cite{MithenPRE2011} and those from the work by  Krimans and Putterman~\cite{KrimansPoF2024} based on a variational approach to hydrodynamics, are in rather good agreement with K\"ahlert's results~\cite{KahlertPoP2024} over a wide range of $\Gamma$. We do not repeat this comparison here. Instead, we consider the MD data of Mithen {\it et al.}~\cite{MithenAIP2012} and K\"ahlert~\cite{KahlertPoP2024} as benchmark data and test the present model and the memory-function approach of Hansen~\cite{HansenJPL1981} against these data.

Mithen {\it et al.}~\cite{MithenAIP2012} fitted their MD numerical results in the vicinity of the onset using the polynomial 
\begin{equation}
 \frac{\omega}{\omega_{\rm p}}= 1 +\frac{b}{2!}(ka)^2+\frac{c}{4!}(ka)^4+\frac{d}{6!}(ka)^6,   
\end{equation}
and mentioned that higher order terms in $k$ contribute negligibly to the quality of the
fit. The values of coefficients $b$, $c$, and $d$ at each coupling strength ($\Gamma=8, 9, 9.5, 10, 11$) are given in Table 1 of Ref.~\cite{MithenAIP2012}. From the values of $b$ we can calculate $c^2$ in Eq.~(\ref{eff_disp}).

Hansen developed a memory function approach to plasmon dispersion of strongly coupled OCP in two and three dimensions~\cite{HansenJPL1981}. The obtained dispersion relation to order $k^2$ can be written as 
\begin{equation}
 \omega^2= \omega_{\rm p}^2 + k^2v_{\rm T}^2\left(3+\delta_1\right),  
\end{equation}
where
\begin{equation}
 \delta_1=  \alpha_2-(\alpha_1+\alpha_2)W'(\omega_{\rm p}\tau_0) 
\end{equation}
with 
\begin{equation}
\alpha_1=1-\frac1T\left(\frac{\partial P}{\partial n}\right)_T=1-\mu, \quad \alpha_2=\frac4{15}u_{\rm ex}(\Gamma)
\end{equation}
and
\begin{equation}
W'(x)=1-xe^{-x^2/2}\int_0^xe^{s^2/2}ds
\end{equation}
being the real part of the standard plasma dispersion  function~\cite{HansenJPL1981}. The isothermal compressibility of the OCP is related to the excess energy as $\mu=1+u_{\rm ex}/3+(\Gamma/9)(\partial u_{\rm ex}/\partial\Gamma)$~\cite{BausPR1980,KhrapakPRE03_2015}. The reduced relaxation time $\omega_{\rm p}\tau_0$ is a parameter in the memory function approximation that was estimated as  $\omega_{\rm p}\tau_0\simeq 0.23\Gamma^{1/2}$ at strong coupling. The structure of this dispersion relation suggests an interpolation between the Bohm-Gross result (\ref{Bohm-Gross}) at weak coupling and the elastic limit of Eq.~(\ref{elast}) at strong coupling. 

The comparison between these results is shown in Fig.~\ref{Fig4}. The numerical results of Mithen {\it et al}.~\cite{MithenAIP2012} and K\"ahlert~\cite{KahlertPoP2024} are consistent and place the onset of negative dispersion at $9<\Gamma<10$. The present viscoelastic model and the memory function approach of Hansen~\cite{HansenJPL1981} are in excellent agreement with this result. Some advantages of the viscoelastic approach are its physical transparency and the explicit identification of the relevant relaxation time with the Maxwell shear relaxation time. In Hansen's approach, the effective relaxation time is instead introduced as a parameter and expressed in terms of the OCP coupling parameter, which makes its extension to other fluids less straightforward. Apart from this difference, the numerical agreement between the two models is remarkable. 

\section{Discussion and conclusion}

A viscoelastic model to describe the Langmuir mode in the OCP has been developed with the main emphasis on the onset of negative dispersion. The model is based on the following important observations. The onset of negative dispersion is associated with the build up of particle-particle correlation and the transition between ideal plasma (gas-like) and strongly coupled plasma (liquid-like) dynamical regimes. This transition is often referred to as a Frenkel crossover. The Frenkel line was previously located at   $\Gamma/\Gamma_{\rm m}\simeq 0.05$~\cite{HuangPRR2023,YuPRE2024}, that is, at $\Gamma\simeq 9$. This correlates very well with specially designed MD simulations, which identified the onset of negative dispersion in the narrow window $\Gamma\simeq 9 -10$~\cite{MithenAIP2012,KorolovCPP2015,KahlertPoP2024}. In this regime, the bulk and shear relaxation times are both comparable to the inverse characteristic Langmuir mode frequency (see Fig.~\ref{Fig1}). Therefore, neither fully viscous nor fully elastic description of the mode is possible. There are two additional simplifications. First, the bulk viscosity can be neglected compared to the shear viscosity, based on the results of extensive MD simulations~\cite{LeVanPRE2025}. Second, the relative difference between the instantaneous and adiabatic moduli is vanishingly small for the OCP (see Fig.~\ref{Fig2}). Hence, the question of which of these moduli should enter the dispersion relation of the Langmuir mode is irrelevant. This consideration leads to Eq.~(\ref{viscoelast}), which demonstrates excellent precision in describing the onset of negative dispersion (see Fig.~\ref{Fig4}). The results of this model agree well with the memory function approach by Hansen~\cite{HansenJPL1981}.

Reproducing the onset of negative dispersion constitutes a stringent test for any theoretical model designed to
accurately describe the collective dynamics of the OCP. Although our present model passes this test, it is necessary to examine its validity in the weak- and strong coupling limits as well. First, we observe that the elastic regime ($\tau_s\omega_{\rm p}\gg 1$) is appropriate in both the weak- and strong-coupling limits. This is obvious from Fig.~\ref{Fig1}.
Although the elastic behavior of a strongly coupled OCP is generally accepted, its occurrence in the weakly coupled regime is perhaps less obvious. However, there is a clear physical explanation for this. The elementary kinetic formula for the shear viscosity coefficient of a gas is $\eta=nmv_{\rm T}\ell$, where $\ell$ is the collision mean free path. In the gaseous regime, the instantaneous elastic moduli contain only a kinetic contribution. For example, the shear modulus is $G_{\infty}=nT$. Thus, the relaxation time becomes $\tau_s=\eta/G_{\infty}=\ell/v_{\rm T}$, which is just the effective collision time. For Coulomb collisions, it is straightforward to obtain $\tau_s\omega_{\rm p}\sim 1/(\Gamma^{3/2}\ln\Lambda)$, where $\ln\Lambda$ is the Coulomb logarithm~\cite{KhrapakPoP2013}. We conclude that $\tau_s\omega_{\rm p}\gg 1$ at weak coupling, in agreement with Fig.~\ref{Fig1}. In the elastic limit, Eq.~(\ref{elast}) is appropriate. Moreover, at weak coupling the excess energy vanishes and we should take $M_{\infty}=3nT$ (only the kinetic contribution survives; the coefficient 3 results from the sum of 5/3, associated with the bulk modulus, and 4/3, associated with the shear modulus), see Eq.~(\ref{M}). This results in a conventional Bohm-Gross dispersion relation of Eq.~(\ref{Bohm-Gross}). Van Kampen discussed the origin of the controversy over the correct form of the dispersion relation in the OCP gas~\cite{VanKampen1957} and concluded, based on kinetic arguments, that physically observable waves should obey the Bohm-Gross dispersion relation. Here, we arrive at the same conclusion from a viscoelastic perspective.

In the strongly coupled regime, the configurational contribution to the longitudinal elastic modulus would dominate. This is where QLCA is appropriate and coincides with Eq.~(\ref{elast}) provided the kinetic contribution is omitted (and ``extended QLCA'' when kinetic contribution is kept). Numerous comparisons, for example, with MD simulation results from Refs.~\cite{HansenPRL1974,SchmidtPRE1997}, demonstrated excellent performance of QLCA in this regime~\cite{GoldenPoP2000,KhrapakAIPAdv2017,KhrapakIEEE2018}.

The developed approach relies heavily on the specific form of the frequency dependence assumed for the viscosity coefficients in Eq.~(\ref{Maxwell}). This assumption is necessary to reproduce Maxwell's ansatz of viscoelasticity, but the question remains as to how accurately it reflects the actual behavior of the frequency-dependent viscosity coefficients. Goree {\it et al}.~\cite{GoreePRE2012} demonstrated that the complex viscosity data for the Yukawa fluid are well described the frequency dependence of Eq.~(\ref{Maxwell}). Recent simulations of LeVan and Baalrud~\cite{LeVanPRE2025} demonstrate that the frequency-dependent bulk viscosity does not diminishes monotonically with frequency and has a local maximum at $\omega\simeq 2\omega_{\rm p}$ instead. Thus, the functional form of Eq.~(\ref{Maxwell}) is less appropriate in this case. However, the bulk viscosity is much smaller than the shear viscosity in the OCP across all coupling strengths~\cite{LeVanPRE2025}. It can therefore be neglected altogether, rendering the question of its exact frequency dependence irrelevant. 

In my previous attempt to describe the onset of negative dispersion in the OCP, the elastic regime was invoked and  the superposition of the kinetic and excess (configurational) terms in the dispersion relation was postulated~\cite{KhrapakPoP10_2016}. The kinetic contribution was described by the Bohm-Gross term, while the correlational effects were related to the excess component of the bulk modulus. This approach was able to describe the onset of negative dispersion upon increasing coupling with a reasonably good accuracy in both three-dimensional and two-dimensional OCPs. In view of the results presented here, this artificial manipulation of the kinetic and configurational terms does not seem justified. Although numerically successful, the model of Ref.~\cite{KhrapakPoP10_2016} did not capture the correct physical picture as also demonstrated in Ref.~\cite{KahlertPoP2024}.

Mainly in the context of dusty plasma, Kaw and Sen developed a phenomenological generalized hydrodynamic (GH) description in which memory effects are responsible for a transition between viscous behavior at low frequencies and an elastic response at high frequencies~\cite{KawPoP1998,KawPoP2001}. Diaw and Murillo subsequently placed GH on a more microscopic footing by deriving moment equations from the BBGKY hierarchy and employing density-functional and collisional closures~\cite{DiawPRE2015}. These models showed a relatively good agreement with MD results for collective dynamics in strongly coupled Yukawa fluids~\cite{OhtaPRL2000,DiawPRE2015}. However, to our knowledge, neither of these GH approaches has been specifically tested against the onset of negative dispersion in the OCP, which would provide a particularly sensitive benchmark for theories of collective dynamics in general.

As a final remark, note that the qualitative behavior of the shear relaxation time shown in Fig.~\ref{Fig1}, is quite common for various simple fluids. It exhibits a minimum near the crossover from gas-like to liquid-like dynamics. Moreover, expressed in macroscopic units, the reduced shear relaxation time at the minima and at the fluid-solid phase transition is numerically quasi-universal for the various systems investigated in Ref.~\cite{KhrapakPRE11_2024}. Although for these other systems the dispersion relation of the longitudinal mode exhibits an acoustic (rather than plasmon) dispersion, it may nevertheless make sense to verify how the concept of viscoelasticity applies generally near the Frenkel crossover.  

\bibliography{SE_Ref}

@PREAMBLE{
 "\providecommand{\noopsort}[1]{}"
 # "\providecommand{\singleletter}[1]{#1}%"
}

@article{RosenfeldPRA1977,
  doi = {10.1103/physreva.15.2545},
  url = {https://doi.org/10.1103/physreva.15.2545},
  year  = {1977},
  month = {jun},
  publisher = {American Physical Society ({APS})},
  volume = {15},
  number = {6},
  pages = {2545--2549},
  author = {Y. Rosenfeld},
  title = {Relation between the transport coefficients and the internal entropy of simple systems},
  journal = {Phys. Rev. A}
}

@article{KhrapakMolPhys2019,
  doi = {10.1080/00268976.2019.1643045},
  url = {https://doi.org/10.1080/00268976.2019.1643045},
  year = {2019},
  month = jul,
  publisher = {Informa {UK} Limited},
  volume = {118},
  number = {6},
  pages = {e1643045},
  author = {S. Khrapak},
  title = {Stokes{\textendash}{E}instein relation in simple fluids revisited},
  journal = {Mol. Phys.}
}

@article{GoldenPoP2000,
  doi = {10.1063/1.873814},
  url = {https://doi.org/10.1063/1.873814},
  year = {2000},
  month = jan,
  publisher = {{AIP} Publishing},
  volume = {7},
  number = {1},
  pages = {14--32},
  author = {K. I. Golden and G. J. Kalman},
  title = {Quasilocalized charge approximation in strongly coupled plasma physics},
  journal = {Phys. Plasmas}
}

@article{CaillolJCP1999,
  doi = {10.1063/1.479965},
  url = {https://doi.org/10.1063/1.479965},
  year = {1999},
  month = oct,
  publisher = {{AIP} Publishing},
  volume = {111},
  number = {14},
  pages = {6538--6547},
  author = {J. M. Caillol},
  title = {Thermodynamic limit of the excess internal energy of the fluid phase of a one-component plasma: A {M}onte {C}arlo study},
  journal = {J. Chem. Phys.}
}

@article{DubinRMP1999,
  doi = {10.1103/revmodphys.71.87},
  url = {https://doi.org/10.1103/revmodphys.71.87},
  year = {1999},
  month = jan,
  publisher = {American Physical Society ({APS})},
  volume = {71},
  number = {1},
  pages = {87--172},
  author = {D. H. E. Dubin and T. M. O'Neil},
  title = {Trapped nonneutral plasmas,  liquids,  and crystals (the thermal equilibrium states)},
  journal = {Rev. Mod. Phys.}
}

@article{IchimaruRMP1982,
  doi = {10.1103/revmodphys.54.1017},
  url = {https://doi.org/10.1103/revmodphys.54.1017},
  year = {1982},
  month = oct,
  publisher = {American Physical Society ({APS})},
  volume = {54},
  number = {4},
  pages = {1017--1059},
  author = {S. Ichimaru},
  title = {Strongly coupled plasmas: {H}igh-density classical plasmas and degenerate electron liquids},
  journal = {Rev. Mod. Phys.}
}

@article{KhrapakPRE03_2015,
  doi = {10.1103/physreve.91.033110},
  url = {https://doi.org/10.1103/physreve.91.033110},
  year = {2015},
  month = mar,
  publisher = {American Physical Society ({APS})},
  volume = {91},
  number = {3},
pages= 033110,
  author = {S. A. Khrapak and H. M. Thomas},
  title = {Fluid approach to evaluate sound velocity in {Y}ukawa systems and complex plasmas},
  journal = {Phys. Rev. E}
}

@article{BrushJCP1966,
  doi = {10.1063/1.1727895},
  url = {https://doi.org/10.1063/1.1727895},
  year  = {1966},
  month = {sep},
  publisher = {{AIP} Publishing},
  volume = {45},
  number = {6},
  pages = {2102--2118},
  author = {S. G. Brush and H. L. Sahlin and E. Teller},
  title = {Monte {C}arlo Study of a One-Component Plasma},
  journal = {J. Chem. Phys.}
}

@article{BausPR1980,
  doi = {10.1016/0370-1573(80)90022-8},
  url = {https://doi.org/10.1016/0370-1573(80)90022-8},
  year  = {1980},
  month = {mar},
  publisher = {Elsevier {BV}},
  volume = {59},
  number = {1},
  pages = {1--94},
  author = {M Baus and J. P. Hansen},
  title = {Statistical mechanics of simple {C}oulomb systems},
  journal = {Phys. Rep.}
}

@article{YazdiPRE2014,
Author = {Yazdi, A. and Ivlev, A. and Khrapak, S. and Thomas, H. and Morfill, G. E. and L\"{o}wen, H. and Wysocki, A. and Sperl, M.},
Title = {Glass-transition properties of {Y}ukawa potentials: From charged point
   particles to hard spheres},
Journal = {Phys. Rev. E},
Year = {2014},
Volume = {89},
Number = {6},
Month = {JUN 30},
DOI = {10.1103/PhysRevE.89.063105},
pages = {063105}
}

@article{DaligaultPRE2014,
  doi = {10.1103/physreve.90.033105},
  url = {https://doi.org/10.1103/physreve.90.033105},
  year  = {2014},
  month = {sep},
  publisher = {American Physical Society ({APS})},
  volume = {90},
  number = {3},
  pages = {033105},
  author = {J. Daligault and K. Rasmussen and S. D. Baalrud},
  title = {Determination of the shear viscosity of the one-component plasma},
  journal = {Phys. Rev. E}
}

@article{VieillefossePRA1975,
  doi = {10.1103/physreva.12.1106},
  url = {https://doi.org/10.1103/physreva.12.1106},
  year  = {1975},
  month = {sep},
  publisher = {American Physical Society ({APS})},
  volume = {12},
  number = {3},
  pages = {1106--1116},
  author = {P. Vieillefosse and J. P. Hansen},
  title = {Statistical mechanics of dense ionized matter. V. Hydrodynamic limit and transport coefficients of the classical one-component plasma},
  journal = {Phys. Rev. A}
}

@article{KhrapakPoP2013,
  doi = {10.1063/1.4804341},
  url = {https://doi.org/10.1063/1.4804341},
  year  = {2013},
  month = {may},
  publisher = {{AIP} Publishing},
  volume = {20},
  number = {5},
  pages = {054501},
  author = {S. A. Khrapak},
  title = {Effective {C}oulomb logarithm for one component plasma},
  journal = {Phys. Plasmas}
}

@article{KhrapakCPP2016,
  doi = {10.1002/ctpp.201500104},
  url = {https://doi.org/10.1002/ctpp.201500104},
  year = {2016},
  month = apr,
  publisher = {Wiley},
  volume = {56},
  number = {3-4},
  pages = {270--280},
  author = {S. A. Khrapak and A. G. Khrapak},
  title = {Internal Energy of the Classical Two- and Three-Dimensional One-Component-Plasma},
  journal = {Contrib. Plasma Phys.}
}

@article{DaligaultPRL2006,
  doi = {10.1103/physrevlett.96.065003},
  url = {https://doi.org/10.1103/physrevlett.96.065003},
  year = {2006},
  month = feb,
  publisher = {American Physical Society ({APS})},
  volume = {96},
  number = {6},
pages = {065003},
  author = {J. Daligault},
  title = {Liquid-State Properties of a One-Component Plasma},
  journal = {Phys. Rev. Lett.}
}

@article{MithenAIP2012,
  doi = {10.1063/1.3679586},
  url = {http://dx.doi.org/10.1063/1.3679586},
  year  = {2012},
  volume = {1421},
  pages = {68},
  publisher = {{AIP} Publishing},
  author = {J. P. Mithen and J. Daligault and G. Gregori},
  title = {Onset of negative dispersion in the one-component plasma},
  journal = {AIP Conf. Proc.}
}

@article{HansenJPL1981,
  doi = {10.1051/jphyslet:019810042017039700},
  url = {http://dx.doi.org/10.1051/jphyslet:019810042017039700},
  year  = {1981},
  publisher = {{EDP} Sciences},
  volume = {42},
  number = {17},
  pages = {397--400},
  author = {J. P. Hansen},
  title = {Plasmon dispersion of the strongly coupled one component plasma in two and three dimensions},
  journal = {J. de Phys. Lett.}
}

@article{KorolovCPP2015,
  doi = {10.1002/ctpp.201400098},
  url = {http://dx.doi.org/10.1002/ctpp.201400098},
  year  = {2015},
  month = {jan},
  publisher = {Wiley-Blackwell},
  volume = {55},
  number = {5},
  pages = {421--427},
  author = {I. Korolov and G. J. Kalman and L. Silvestri and Z. Donk{\'{o}}},
  title = {The Dynamical Structure Function of the One-Component Plasma Revisited},
  journal = {Contrib. Plasma Phys.}
}

@article{DonkoPRL2002,
  doi = {10.1103/physrevlett.88.225001},
  url = {https://doi.org/10.1103/physrevlett.88.225001},
  year = {2002},
  month = may,
  publisher = {American Physical Society ({APS})},
  volume = {88},
  number = {22},
pages = {225001},
  author = {Z. Donko and G. J. Kalman and K. I. Golden},
  title = {Caging of Particles in One-Component Plasmas},
  journal = {Phys. Rev. Lett.}
}

@article{SchmidtPRE1997,
  doi = {10.1103/physreve.56.7310},
  url = {https://doi.org/10.1103/physreve.56.7310},
  year = {1997},
  month = dec,
  publisher = {American Physical Society ({APS})},
  volume = {56},
  number = {6},
  pages = {7310--7313},
  author = {P. Schmidt and G. Zwicknagel and P. -G. Reinhard and C. Toepffer},
  title = {Longitudinal and transversal collective modes in strongly correlated plasmas},
  journal = {Phys. Rev. E}
}

@article{GoreePRE2012,
  doi = {10.1103/physreve.85.066401},
  url = {https://doi.org/10.1103/physreve.85.066401},
  year = {2012},
  month = jun,
  publisher = {American Physical Society ({APS})},
  volume = {85},
  number = {6},
pages = {066401},
  author = {J. Goree and Z. Donk{\'{o}} and P. Hartmann},
  title = {Cutoff wave number for shear waves and {M}axwell relaxation time in {Y}ukawa liquids},
  journal = {Phys. Rev. E}
}

@BOOK{Meier2002,
	AUTHOR = {Meier, K.},
	YEAR = {2002},
	TITLE = {Computer Simulation and Interpretation of the Transport Coefficients of the {L}ennard-{J}ones Model Fluid (PhD Thesis)},
	EDITION = {},
	ISBN = {978-3-832-20968-1},
	PUBLISHER = {Shaker},
	ADDRESS = {Aachen},
}

@article{ZwanzigJCP1965,
	doi = {10.1063/1.1696718},
	url = {https://doi.org/10.1063%2F1.1696718},
	year = 1965,
	month = {dec},
	publisher = {{AIP} Publishing},
	volume = {43},
	number = {12},
	pages = {4464--4471},
	author = {R. Zwanzig and R. D. Mountain},
	title = {High-Frequency Elastic Moduli of Simple Fluids},
	journal = {J. Chem. Phys.}
}

@article{KhrapakIEEE2018,
	doi = {10.1109/tps.2017.2763741},
	url = {https://doi.org/10.1109%2Ftps.2017.2763741},
	year = 2018,
	month = {apr},
	publisher = {Institute of Electrical and Electronics Engineers ({IEEE})},
	volume = {46},
	number = {4},
	pages = {737--742},
	author = {S. Khrapak and A. Khrapak},
	title = {Simple Dispersion Relations for {C}oulomb and {Y}ukawa Fluids},
	journal = {{IEEE} Trans. Plasma Sci.}
}

@article{KhrapakPRE01_2021,
  doi = {10.1103/physreve.103.013207},
  year = {2021},
  month = jan,
  publisher = {American Physical Society ({APS})},
  volume = {103},
  number = {1},
pages = {013207},
  author = {S. A. Khrapak},
  title = {Vibrational model of thermal conduction for fluids with soft interactions},
  journal = {Phys. Rev. E}
}

@article{KhrapakAIPAdv2017,
  doi = {10.1063/1.5002130},
  url = {https://doi.org/10.1063/1.5002130},
  year = {2017},
  month = dec,
  publisher = {{AIP} Publishing},
  volume = {7},
  number = {12},
  pages = {125026},
  author = {S. A. Khrapak},
  title = {Practical dispersion relations for strongly coupled plasma fluids},
  journal = {{AIP} Adv.}
}

@article{BrazhkinPRE2012,
  doi = {10.1103/physreve.85.031203},
  url = {https://doi.org/10.1103/physreve.85.031203},
  year = {2012},
  month = mar,
  publisher = {American Physical Society ({APS})},
  volume = {85},
  number = {3},
pages = {031203},
  author = {V. V. Brazhkin and Yu. D. Fomin and A. G. Lyapin and V. N. Ryzhov and K. Trachenko},
  title = {Two liquid states of matter: A dynamic line on a phase diagram},
  journal = {Phys. Rev. E}
}

@article{KahlertPRR2020,
  doi = {10.1103/physrevresearch.2.033287},
  url = {https://doi.org/10.1103/physrevresearch.2.033287},
  year = {2020},
  month = aug,
  publisher = {American Physical Society ({APS})},
  volume = {2},
  number = {3},
pages = {033287},
  author = {H. K\"{a}hlert},
  title = {Thermodynamic and transport coefficients from the dynamic structure factor of {Y}ukawa liquids},
  journal = {Phys. Rev. Research}
}

@article{KhrapakPRE10_2021,
  doi = {10.1103/physreve.104.044110},
  url = {https://doi.org/10.1103/physreve.104.044110},
  year = {2021},
  month = oct,
  publisher = {American Physical Society ({APS})},
  volume = {104},
  number = {4},
pages = {044110}, 
  author = {S. A. Khrapak and A. G. Khrapak},
  title = {Excess entropy and {S}tokes-{E}instein relation in simple fluids},
 journal = {Phys. Rev. E}
}

@ARTICLE{BrazhkinPRL2013,
  title     = "Liquid-gas'' transition in the supercritical region:
               fundamental changes in the particle dynamics",
  author    = "Brazhkin, V. V. and Fomin, Yu. D. and Lyapin, A. G. and Ryzhov, V. N.
               and Tsiok, E. N. and Trachenko, K.",
  journal   = "Phys. Rev. Lett.",
  publisher = "American Physical Society (APS)",
  volume    =  111,
  number    =  14,
  pages     = "145901",
  month     =  oct,
  year      =  2013,
  copyright = "http://link.aps.org/licenses/aps-default-license"
 }

@article{KhrapakPoP08_2021,
  doi = {10.1063/5.0056763},
  url = {https://doi.org/10.1063/5.0056763},
  year = {2021},
  month = aug,
  publisher = {{AIP} Publishing},
  volume = {28},
  number = {8},
  pages = {084501},
  author = {S. A. Khrapak},
  title = {Thermal conductivity of strongly coupled {Y}ukawa fluids},
journal = {Phys. Plasmas}
}

@article{KhrapakMolecules12_2021,
  doi = {10.3390/molecules26247499},
  url = {https://doi.org/10.3390/molecules26247499},
  year = {2021},
  month = dec,
  publisher = {{MDPI} {AG}},
  volume = {26},
  number = {24},
  pages = {7499},
  author = {S. A. Khrapak},
  title = {Self-Diffusion in Simple Liquids as a Random Walk Process},
  journal = {Molecules}
}

@article{KhrapakPoF2022,
  doi = {10.1063/5.0082465},
  url = {https://doi.org/10.1063/5.0082465},
  year = {2022},
  month = feb,
  publisher = {{AIP} Publishing},
  volume = {34},
  number = {2},
  pages = {027102},
  author = {S. A. Khrapak and A. G. Khrapak},
  title = {Minima of shear viscosity and thermal conductivity coefficients of classical fluids},
  journal = {Phys. Fluids}
}

@article{OhtaPRL2000,
  doi = {10.1103/physrevlett.84.6026},
  url = {https://doi.org/10.1103/physrevlett.84.6026},
  year = {2000},
  month = jun,
  publisher = {American Physical Society ({APS})},
  volume = {84},
  number = {26},
  pages = {6026--6029},
  author = {H. Ohta and S. Hamaguchi},
  title = {Wave Dispersion Relations in {Y}ukawa Fluids},
  journal = {Phys. Rev. Lett.}
}

@book{LL_Fluids,
  title={Fluid Mechanics},
  author={Landau, L. D. and Lifshitz, E. M},
  year={1987},
  publisher={Butterworth-Heinemann, Oxford}
}

@article{KhrapakPRE12_2023,
  title = {Vibrational model for thermal conductivity of {L}ennard-{J}ones fluids: {A}pplicability domain and accuracy level},
  volume = {108},
  ISSN = {2470-0053},
  url = {http://dx.doi.org/10.1103/PhysRevE.108.064129},
  DOI = {10.1103/physreve.108.064129},
  number = {6},
  pages = {064129},
  journal = {Phy. Rev. E},
  publisher = {American Physical Society (APS)},
  author = {Khrapak,  S. A. and Khrapak,  A. G.},
  year = {2023},
  month = dec 
}

@article{HuangPRR2023,
  title = {Revealing the supercritical dynamics of dusty plasmas and their liquidlike to gaslike dynamical crossover},
  volume = {5},
  ISSN = {2643-1564},
  url = {http://dx.doi.org/10.1103/PhysRevResearch.5.013149},
  DOI = {10.1103/physrevresearch.5.013149},
  number = {1},
  pages = {013149},
  journal = {Phys. Rev. Research},
  publisher = {American Physical Society (APS)},
  author = {Huang,  D. and Baggioli,  M. and Lu,  S. and Ma,  Z. and Feng,  Y.},
  year = {2023},
  month = feb 
}

@article{CardenasPhysB2004,
  title = {Mean-field theory of the glass transition in the one-component classical plasma},
  volume = {351},
  ISSN = {0921-4526},
  url = {http://dx.doi.org/10.1016/j.physb.2004.05.022},
  DOI = {10.1016/j.physb.2004.05.022},
  number = {1–2},
  journal = {Phys. B: Condens. Matter},
  publisher = {Elsevier BV},
  author = {Cardenas,  M and Tosi,  M.P},
  year = {2004},
  month = aug,
  pages = {137}
}

@article{YuPRE2024,
  title = {Universal scaling of transverse sound speed and its isomorphic property in {Y}ukawa fluids},
  volume = {109},
  ISSN = {2470-0053},
  url = {http://dx.doi.org/10.1103/PhysRevE.109.035202},
  DOI = {10.1103/physreve.109.035202},
  number = {3},
  journal = {Phys. Rev. E},
  publisher = {American Physical Society (APS)},
  author = {Yu,  N. and Huang,  D. and Lu,  S. and Khrapak,  S. and Feng,  Y.},
  year = {2024},
  pages = {035202},
  month = mar 
}

@article{KawPoP2001,
  title = {Collective modes in a strongly coupled dusty plasma},
  volume = {8},
  ISSN = {1089-7674},
  url = {http://dx.doi.org/10.1063/1.1348335},
  DOI = {10.1063/1.1348335},
  number = {5},
  journal = {Phys. Plasmas},
  publisher = {AIP Publishing},
  author = {Kaw,  P. K.},
  year = {2001},
  month = may,
  pages = {1870}
}

@article{IchimaruPRL1986,
  title = {Generalized viscoelastic theory of the glass transition for strongly coupled,  classical,  one-component plasmas},
  volume = {56},
  ISSN = {0031-9007},
  url = {http://dx.doi.org/10.1103/PhysRevLett.56.2815},
  DOI = {10.1103/physrevlett.56.2815},
  number = {26},
  journal = {Phys. Rev. Lett.},
  publisher = {American Physical Society (APS)},
  author = {Ichimaru,  S. and Tanaka,  S.},
  year = {1986},
  month = jun,
  pages = {2815}
}

@article{CastelloMolecules2021,
  title = {Theoretical Estimate of the Glass Transition Line of {Y}ukawa One-Component Plasmas},
  volume = {26},
  ISSN = {1420-3049},
  url = {http://dx.doi.org/10.3390/molecules26030669},
  DOI = {10.3390/molecules26030669},
  number = {3},
  journal = {Molecules},
  publisher = {MDPI AG},
  author = {Lucco Castello,  F. and Tolias,  P.},
  year = {2021},
  month = jan,
  pages = {669}
}

@BOOK{TrachenkoBook,
  title     = "Theory of liquids: {F}rom excitations to Thermodynamics",
  author    = "Trachenko, K.",
  publisher = "Cambridge University Press",
  month     =  aug,
  year      =  2023,
  address   = "Cambridge, England"
}

@article{KhrapakPRE09_2024,
  title = {Entropy of strongly coupled {Y}ukawa fluids},
  volume = {110},
  ISSN = {2470-0053},
  url = {http://dx.doi.org/10.1103/PhysRevE.110.034602},
  DOI = {10.1103/physreve.110.034602},
  number = {3},
pages = {034602},
  journal = {Phys. Rev. E},
  publisher = {American Physical Society (APS)},
  author = {Khrapak,  S. A.},
  year = {2024},
  month = sep 
}

@article{TanakaPRA1987,
  title = {Dynamic theory of correlations in strongly coupled,  classical one-component plasmas: {G}lass transition in the generalized viscoelastic formalism},
  volume = {35},
  ISSN = {0556-2791},
  url = {http://dx.doi.org/10.1103/PhysRevA.35.4743},
  DOI = {10.1103/physreva.35.4743},
  number = {11},
  journal = {Phys. Rev. A},
  publisher = {American Physical Society (APS)},
  author = {Tanaka,  S. and Ichimaru,  S.},
  year = {1987},
  month = jun,
  pages = {4743–4754}
}

@article{KhrapakJCP2024_glass,
  title = {Shoving model and the glass transition in one-component plasma},
  volume = {160},
  ISSN = {1089-7690},
  url = {http://dx.doi.org/10.1063/5.0207393},
  DOI = {10.1063/5.0207393},
  number = {16},
  journal = {J. Chem. Phys.},
  publisher = {AIP Publishing},
  author = {Khrapak,  S. A.},
  year = {2024},
  pages = {166101},
  month = apr 
}

@article{MountainJCP1966,
  title = {Shear Relaxation Times of Simple Fluids},
  volume = {44},
  ISSN = {1089-7690},
  url = {http://dx.doi.org/10.1063/1.1727124},
  DOI = {10.1063/1.1727124},
  number = {7},
  journal = {J. Chem. Phys.},
  publisher = {AIP Publishing},
  author = {Mountain,  R. D. and Zwanzig,  R.},
  year = {1966},
  month = apr,
  pages = {2777–2779}
}

@article{KhrapakPRE11_2024,
  title = {Quasiuniversal behavior of shear relaxation times in simple fluids},
  volume = {110},
  ISSN = {2470-0053},
  url = {http://dx.doi.org/10.1103/PhysRevE.110.054101},
  DOI = {10.1103/physreve.110.054101},
  number = {5},
  journal = {Phys. Rev. E},
  publisher = {American Physical Society (APS)},
  author = {Khrapak,  S. A. and Khrapak,  A. G.},
  year = {2024},
  pages = {054101},
  month = nov 
}

@article{KhrapakPRE07_2025,
  title = {Transport properties of supercritical methane},
  volume = {112},
  ISSN = {2470-0053},
  url = {http://dx.doi.org/10.1103/kpsb-wvxl},
  DOI = {10.1103/kpsb-wvxl},
  number = {1},
  journal = {Phys. Rev. E},
  publisher = {American Physical Society (APS)},
  author = {Khrapak,  S. A. and Formisano,  F. and Bove,  L. E.},
  year = {2025},
  pages = {015422},
  month = jul 
}

@BOOK{FortovBook-StronglyCoupledPlasma,
  title     = "Physics of strongly coupled plasma",
  author    = "Fortov, V. and Iakubov, I. and Khrapak, A.",
  publisher = "Oxford University Press",
  series    = "International Series of Monographs on Physics",
  month     =  nov,
  year      =  2006,
  address   = "London, England"
}

@article{HansenPRL1974,
  title = {Velocity Autocorrelation Function and Dynamical Structure Factor of the Classical One-Component Plasma},
  volume = {32},
  ISSN = {0031-9007},
  url = {http://dx.doi.org/10.1103/PhysRevLett.32.277},
  DOI = {10.1103/physrevlett.32.277},
  number = {6},
  journal = {Phys. Rev. Lett.},
  publisher = {American Physical Society (APS)},
  author = {Hansen,  J. P. and Pollock,  E. L. and McDonald,  I. R.},
  year = {1974},
  month = Feb,
  pages = {277–280}
}

@article{CariniPLA1980,
  title = {Plasmon dispersion for strong coupling},
  volume = {78},
  ISSN = {0375-9601},
  url = {http://dx.doi.org/10.1016/0375-9601(80)90421-1},
  DOI = {10.1016/0375-9601(80)90421-1},
  number = {5-6},
  journal = {Phys. Lett. A},
  publisher = {Elsevier BV},
  author = {Carini,  P. and Kalman,  G. and Golden,  K.},
  year = {1980},
  month = Sept,
  pages = {450–453}
}

@article{KhrapakPoP10_2016,
  title = {Onset of negative dispersion in one-component-plasma revisited},
  volume = {23},
  ISSN = {1089-7674},
  url = {http://dx.doi.org/10.1063/1.4965903},
  DOI = {10.1063/1.4965903},
  number = {10},
  journal = {Phys. Plasmas},
  publisher = {AIP Publishing},
  author = {Khrapak,  S.},
  year = {2016},
 pages = {104506},
  month = Oct 
}

@article{LeVanPRE2025,
  title = {Intrinsic bulk viscosity of the one-component plasma},
  volume = {111},
  ISSN = {2470-0053},
  url = {http://dx.doi.org/10.1103/PhysRevE.111.015202},
  DOI = {10.1103/physreve.111.015202},
  number = {1},
  journal = {Phys. Rev. E},
  publisher = {American Physical Society (APS)},
  author = {LeVan,  J. and Baalrud,  S.},
  year = {2025},
  pages = {015202},
  month = Jan 
}

@article{MithenPRE2011,
  title = {Extent of validity of the hydrodynamic description of ions in dense plasmas},
  volume = {83},
  ISSN = {1550-2376},
  url = {http://dx.doi.org/10.1103/PhysRevE.83.015401},
  DOI = {10.1103/physreve.83.015401},
  number = {1},
  journal = {Phys. Rev. E},
  publisher = {American Physical Society (APS)},
  author = {Mithen,  J. P. and Daligault,  J. and Gregori,  G.},
  year = {2011},
  pages ={015401},
  month = Jan 
}

@article{KahlertPoP2024,
  title = {Dynamic local field correction of the one-component plasma},
  volume = {31},
  ISSN = {1089-7674},
  url = {http://dx.doi.org/10.1063/5.0229805},
  DOI = {10.1063/5.0229805},
  number = {9},
  journal = {Phys. Plasmas},
  publisher = {AIP Publishing},
  author = {K\"{a}hlert,  H.},
  pages = {092109},
  year = {2024},
  month = Sept 
}

@article{KrimansPoF2024,
  title = {Variational principles for the hydrodynamics of the classical one-component plasma},
  volume = {36},
  ISSN = {1089-7666},
  url = {http://dx.doi.org/10.1063/5.0194352},
  DOI = {10.1063/5.0194352},
  number = {3},
  journal = {Phys. Fluids},
  publisher = {AIP Publishing},
  author = {Krimans,  D. and Putterman,  S.},
  pages = {037131},
  year = {2024},
  month = Mar 
}

@article{MountainJCP1968,
  title = {Relaxation Times for the Volume Viscosity of Simple Fluids},
  volume = {48},
  ISSN = {1089-7690},
  url = {http://dx.doi.org/10.1063/1.1669412},
  DOI = {10.1063/1.1669412},
  number = {5},
  journal = {J. Chem. Phys.},
  publisher = {AIP Publishing},
  author = {Mountain,  R. D.},
  year = {1968},
  month = Mar,
  pages = {2189–2190}
}

@article{KawPoP1998,
  title = {Low frequency modes in strongly coupled dusty plasmas},
  volume = {5},
  ISSN = {1089-7674},
  url = {http://dx.doi.org/10.1063/1.873073},
  DOI = {10.1063/1.873073},
  number = {10},
  journal = {Phys. Plasmas},
  publisher = {AIP Publishing},
  author = {Kaw,  P. K. and Sen,  A.},
  year = {1998},
  month = Oct,
  pages = {3552–3559}
}

@article{DiawPRE2015,
  title = {Generalized hydrodynamics model for strongly coupled plasmas},
  volume = {92},
  ISSN = {1550-2376},
  url = {http://dx.doi.org/10.1103/PhysRevE.92.013107},
  DOI = {10.1103/physreve.92.013107},
  number = {1},
  journal = {Phys. Rev. E},
  publisher = {American Physical Society (APS)},
  author = {Diaw,  A. and Murillo,  M. S.},
  year = {2015},
  pages = {013107},
  month = July 
}

@article{VanKampen1957,
  title = {The dispersion equation for plasma waves},
  volume = {23},
  ISSN = {0031-8914},
  url = {http://dx.doi.org/10.1016/S0031-8914(57)93718-7},
  DOI = {10.1016/s0031-8914(57)93718-7},
  number = {6-10},
  journal = {Physica},
  publisher = {Elsevier BV},
  author = {Van Kampen,  N.G.},
  year = {1957},
  month = Jan,
  pages = {641–650}
}

@article{BohmPR1949,
  title = {Theory of Plasma Oscillations. {A}. {O}rigin of Medium-Like Behavior},
  volume = {75},
  ISSN = {0031-899X},
  url = {http://dx.doi.org/10.1103/PhysRev.75.1851},
  DOI = {10.1103/physrev.75.1851},
  number = {12},
  journal = {Phys. Rev,},
  publisher = {American Physical Society (APS)},
  author = {Bohm,  D. and Gross,  E. P.},
  year = {1949},
  month = June,
  pages = {1851–1864}
}

\end{document}